\documentclass[aps,prx,twocolumn,superscriptaddress,nofootinbib,longbibliography,floatfix,10pt]{revtex4-2}
\usepackage{array}[=2016-10-06]
\usepackage{tabularx}
\usepackage{amsmath,amssymb}
\usepackage{graphicx}
\usepackage{booktabs}
\usepackage{multirow}
\usepackage{tabularx}
\usepackage{xcolor}
\usepackage{braket}
\usepackage{tikz}
\usetikzlibrary{arrows.meta, positioning, calc, fit, backgrounds, fadings}
\usepackage{quantikz}
\usepackage{enumitem}
\usepackage[colorlinks=true,allcolors=blue]{hyperref}

\makeatletter\let\check@deferlist@stuck\@gobble\makeatother

\definecolor{okblue}{RGB}{0,114,178}     
\definecolor{oksky}{RGB}{86,180,233}     
\definecolor{okpurple}{RGB}{204,121,167} 
\definecolor{okorange}{RGB}{230,159,0}   
\definecolor{okgreen}{RGB}{0,158,115}    
\definecolor{okgrey}{RGB}{90,95,105}     
\definecolor{okvermillion}{RGB}{213,94,0}
\definecolor{gardenring}{RGB}{60,60,66}  
\definecolor{clawring}{RGB}{213,94,0}    

\newcommand{\qperfect}{QPerfect SAS, European Center for Quantum Sciences, 23 rue du Loess, Strasbourg, 67200, France}
\newcommand{\cesq}{University of Strasbourg and CNRS, CESQ and ISIS (UMR 7006), Strasbourg, 67200, France}
\newcommand{\usias}{University of Strasbourg Institute for Advanced Study (USIAS)}

\begin{document}

\title{Theseus: An end-to-end architecture for continuously operating fault-tolerant neutral-atom quantum memory}

\author{Adrian Skasberg Aasen}
\email{adrian.aasen@qperfect.io}
\affiliation{\qperfect}
\author{Samuel Crew}
\affiliation{\qperfect}
\author{Tom Hartweg}
\affiliation{\qperfect}
\affiliation{\cesq}
\author{Stanimir S.~Kondov}
\affiliation{\cesq}
\affiliation{\usias}
\author{Laura Pecorari}
\affiliation{\cesq}
\author{Hugo Perrin}
\affiliation{\qperfect}
\author{Asier Pi\~neiro Orioli}
\email{asier.pineiro@qperfect.io}
\affiliation{\qperfect}

\author{Guido Pupillo}
\affiliation{\qperfect}
\affiliation{\cesq}
\author{Shannon Whitlock}
\affiliation{\cesq}

\date{\today}

\begin{abstract}

We present Theseus, an architecture for a continuously operating fault-tolerant quantum memory based on neutral atoms.
The fundamental unit is a memory core storing several logical qubit patches that share interaction, readout and reload zones, and are repeatedly serviced through quantum error correction and loss-detection units that replace the atoms through teleportation. We consider a particular physical implementation based on $^{171}$Yb and compile a complete end-to-end error-correction and atom refresh cycle for the rotated surface code including atom transport, gates, imaging, reload, sorting, and reset. The timing and noise models of each operation are based on low-level atomic simulations and experimentally motivated parameters and include atom loss. The resulting service time is approximately $5$ to $8\,\mathrm{ms}$ over code distances $d=3$--$11$, mostly dominated by transport over gates, imaging or reset, and scaling approximately linearly with $d$. Using loss-aware decoding, we obtain logical error suppression factors of $\Lambda_X=4.0$ and $\Lambda_Z=6.5$ for the $X$- and $Z$-basis memories, respectively. In the configuration studied here, a single memory core can host up to nine $d=11$ patches with a lifetime of $1.8\times10^4\,\mathrm{s}$ per logical qubit using $11.4\,$W of peak trapping power.
Extending the core with more patches increases storage idle time from queueing and degrades the performance, but only after 40 patches for $d=11$. Theseus thus connects a complete physical operating cycle to the lifetime and capacity of a continuously maintained logical memory.
\end{abstract}

\maketitle

\section{Introduction}
\label{sec:intro}

\begin{figure*}[tbp]
\centering
\includegraphics[width=\textwidth]{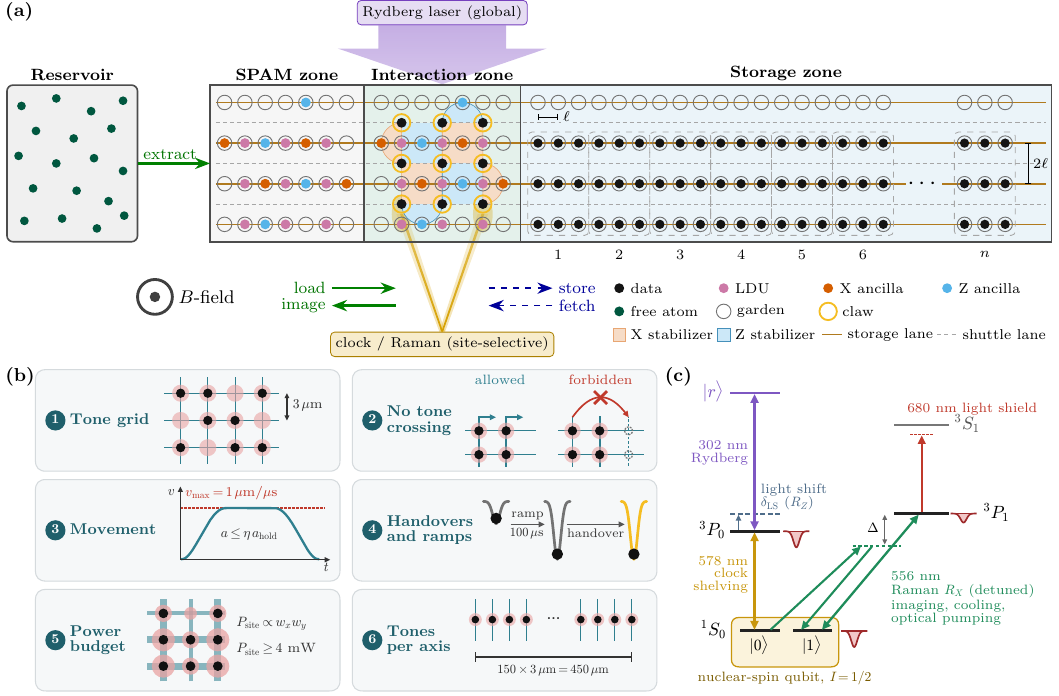}
\caption{(a) The Theseus architecture: one core of the surface-code memory, drawn for $d=3$ on the trap grid. Filled discs are atoms, colored by role; rings are trap sites, colored by the array that generates them. A magnetic field $B=100\,\mathrm{G}$ normal to the plane ($\odot$) covers the whole field of view. One Theseus core consists of the quasi-static garden, with $d+1$ rows of sites on storage lanes $2\ell$ apart and shuttle lanes free of garden sites between them, the claw and the reservoir claw. The garden holds the $(2d+1)\times(d+1)$ sites of the SPAM zone and of the interaction zone and the stored data patches, $d$ columns each, compressed to the pitch $\ell$ on the storage lanes of the data rows; there the top row of sites stays empty and can be shared with the core above. The interaction zone lies under the global Rydberg laser and the site-selective clock and Raman beams; the stabilizers are drawn underneath. Arrows show the atom flow of one service cycle (Sec.~\ref{sec:high-level-design}).
(b) The acousto-optic-deflector constraints of Sec.~\ref{sec:rules-hardware}, numbered as in the text: (1) every pair of $x$ and $y$ tones makes a trap site, at a pitch of at least $\ell$; (2) tones move whole rows and columns and never cross; (3) a move follows a minimum-jerk profile, with speed at most $v_{\max}$ and peak acceleration at most $\eta\,a_{\rm hold}$; (4) a handover requires traps of equal position, power and velocity and is instantaneous, while ramping a trap between two depths takes $t_{\rm ramp}$; (5) the power of a site is the product of its two tone weights and at least $P_{\min}$; (6) each axis holds at most $N_{\rm tone}$ tones, over $N_{\rm tone}\ell$.
(c) Level structure of $^{171}$Yb and the transitions used. The qubit is the nuclear spin of the $^1S_0$ ground state. The 578~nm clock laser shelves it into $^3P_0$, which the 302~nm Rydberg laser couples to $|r\rangle$; a light shift $\delta_{\rm LS}$ of the shelved atom gives $R_Z$. The 556~nm light drives the Raman rotation $R_X$, detuned by $\Delta$ from $^3P_1$, and, on the $^1S_0$--$^3P_1$ line, imaging, cooling and optical pumping. The 680~nm light shield is detuned from the $^3P_1$--$^3S_1$ transition. The tweezer potential (red) is the same for $^1S_0$ and $^3P_0$.}
\label{fig:arch-toplevel}
\end{figure*}

Neutral atoms in optical tweezer arrays have emerged as a leading platform for fault-tolerant quantum computing.
Arrays of hundreds to thousands of individually addressable atoms have been demonstrated~\cite{Manetsch2025,Chiu2025,Bluvstein2025,Reichardt2024}, while Rydberg entangling gates have reached error probabilities below $0.2\%$~\cite{Evered2026}. Below-threshold quantum error correction and logical operations have now been demonstrated experimentally~\cite{Bluvstein2023,Bluvstein2025,Muniz2025}, and theoretical progress in high-rate qLDPC codes offers a route towards substantially reduced encoding overheads~\cite{XuReconfig2024,Pecorari2025,Tripier2026,Zhao2026,bhardwaj2026,zink2026}.
Combining these pieces into a comprehensive architecture with the required performance is an important remaining challenge which can greatly benefit from theory-hardware co-design informed by accurate resource and error estimations, as we present in this work.

Long-duration operation places requirements on a neutral-atom processor that go beyond gate fidelity. Atom loss and heating progressively degrade the physical register of qubits, while loading, imaging, classical processing, and rearrangement can contribute substantially to the wall-clock cycle time. Defect-free assembly of large arrays may require multiple rearrangement passes~\cite{Bluvstein2025,Manetsch2025}, and measurement, replacement, and reinitialisation must be incorporated into the operation of a fault-tolerant architecture. Recent experiments have made substantial progress towards sustained neutral-atom operation. Fast and low-loss readout reduces measurement overhead~\cite{Falconi2025,Tsai2026,Qiu2026}, while continuous loading from an atomic reservoir allows atoms to be replenished without completely rebuilding the atom array~\cite{Chiu2025,Li2025,computing2026quantum}. Notably, Ref.~\cite{computing2026quantum} combines mid-circuit measurement, replacement of lost qubits, and reservoir reloading with repeated toric-code syndrome extraction, demonstrating preservation of logical information through up to 90 error-correction cycles and establishing a route towards indefinite coherent operation. Moreover, zoned neutral-atom architectures have separated storage, interaction, readout, and reservoir regions while incorporating repeated error correction, atom reuse, and refilling~\cite{Bluvstein2025}.

An important next question is how to use these capabilities to design a scalable quantum memory. In a fault-tolerant quantum computer, many logical qubits may remain idle while other blocks undergo logical gates, measurement, classical feed-forward, routing, or magic-state production. A practical memory must therefore maintain many encoded states while servicing them frequently enough to suppress logical errors~\cite{DuckeringVirtual2020}, without requiring control resources or transport overheads to grow prohibitively with memory size or code distance.
Recent architectural work has begun to co-design atom movement, loss correction, compilation, and decoding~\cite{sharma2026loss,ueno2026naqsim}, to develop compilers for zoned processors~\cite{StadeRoutingQCE2024,LinZAC2025} and logical-level frameworks~\cite{Sunami2025}, to jointly optimise qubit placement and syndrome extraction~\cite{GaoNEAT2026}, and to estimate error and space-time costs for different codes and operations~\cite{XuReconfig2024,ViszlaiQSIEVE2026}. 
These works are often based on experimentally-informed assumptions for the underlying physical operations; however, a full account of all relevant experimental details and hardware constraints put into a comprehensive architecture is less common.

In this work, we address this systems problem with \emph{Theseus},\footnote{After the Ship of Theseus paradox: the logical state persists while the physical atoms carrying it are continually replaced.} a detailed architecture for continuously serviced fault-tolerant neutral-atom quantum memory (Fig.~\ref{fig:arch-toplevel}). We present an $^{171}$Yb physical implementation and compile a complete service cycle, from atom extraction and preparation through shuttling and gates to loss-aware readout and decoding, with timings and error channels taken from physics-level simulations. Stored logical patches are brought cyclically to a shared interaction region, where the encoded state is transferred onto freshly prepared atoms and a round of quantum error correction is performed before the patch is returned to storage. Rather than replacing only atoms that have been lost, Theseus replaces the complete physical data register during every service cycle. The implementation studied here uses three independently controlled two-dimensional acousto-optic-deflector (AOD) arrays and combines continuous atom supply, lane-interlaced block transport, readout and recycling, teleportation-based physical-qubit refresh, and logical storage.

\subsection*{Contributions}
Our main contributions are:

\begin{enumerate}

\item \textbf{Physical implementation and execution schedule.}
We specify a $^{171}$Yb implementation of a rotated surface-code memory and compile a complete error-correction cycle down to individual physical operations. From the resulting schedule, we derive the cycle duration and trapping-power requirements. At full capacity, a cycle takes approximately $5$--$8\,\mathrm{ms}$ for code distances $d=3$--$11$. 

\item \textbf{A detailed model of the physical operation.}
We specify the trap layout, hardware constraints, atom movements and handovers, gates, imaging, reset, and recycling operations. Durations and error channels are obtained from AtomTwin \cite{whitlock2026} simulations and experimentally motivated parameters. This gives a noisy circuit for the complete service cycle, as well as a closed-form expression for its duration.

\item \textbf{Logical memory performance derived from the physical schedule.}
We combine the compiled service cycle with loss-aware decoding to determine logical error rates, memory lifetimes, and the number of logical patches that can share an interaction region. Under the noise model considered here, we find an estimated lifetime of $1.8\times10^4\,\mathrm{s}$ at $d=11$. At this distance, the basic layout of a single storage module hosts nine logical patches, while the timing model for expanded storage predicts that one interaction region can service up to about $40$ patches without reducing their optimal memory lifetime.

\end{enumerate}

\subsection*{Outline}

The paper is organised as follows. In Sec.~\ref{sec:rules} we introduce the hardware and operation model used to compile and evaluate the architecture. In Sec.~\ref{sec:architecture} we describe the Theseus layout, storage scheme, and physical operating primitives. In Sec.~\ref{sec:schedule} we construct a complete loss-detection and error-correction cycle for the rotated surface code. In Sec.~\ref{sec:runtime} we analyse the resulting cycle runtime and trapping power. In Sec.~\ref{sec:ler} we combine the runtime model with a noise model derived from atomic physics to assess logical error rates, memory lifetimes, and storage capacity. We discuss the results and possible extensions in Sec.~\ref{sec:outlook}. The noise model and simulation details, the physical operating point and the full schedule are given in Appendices~\ref{app:noise_model_details}--\ref{app:schedule}.

\section{Hardware model}
\label{sec:rules}

We first describe the hardware constraints used to construct the Theseus architecture and schedules in the work that follows. The model specifies how tweezer arrays hold and transport atoms, how atoms are transferred between arrays, and where gates, readout, and reset can be performed.
Table~\ref{tab:parameters} summarises the hardware parameters and the values used in the remainder of this work, and Fig.~\ref{fig:arch-toplevel}(b) illustrates the highlighted constraints.

\subsection{AOD constraints}
\label{sec:rules-hardware}
\label{sec:transport-model}

The Theseus memory uses two-dimensional acousto-optic-deflector (AOD) arrays, all within the field of view $A$, which may contain several arrays. Each array is driven by sets of $x$ and $y$ tones. Every schedule must satisfy the following six constraints on these arrays, one for each panel of Fig.~\ref{fig:arch-toplevel}(b).

\begin{quote}
\textbf{Constraint 1 (tone grid).} \emph{Every pair of an $x$ tone and a $y$ tone of an array produces a trap site. Tones on the same axis remain separated by at least $\ell$. Atoms from different AODs are separated by at least the gate distance $r_\mathrm{CZ}$.}
\end{quote}
\noindent The sites therefore form a rectangular grid: $n_x$ tones along one axis and $n_y$ along the other produce $n_x n_y$ sites. A site may hold an atom or remain empty. The tone spacing is set by optical resolution and interference between neighbouring tones, and the gate distance by the range of the two-qubit interaction.

\begin{quote}
\textbf{Constraint 2 (no tone crossing).} \emph{Tones on the same axis never cross. A tone should not be switched off when it holds atoms, except when specified within a gate protocol.}
\end{quote}
\noindent Moving a tone moves the corresponding row or column of traps. Atoms can therefore be transported collectively as rows, columns, or rectangular blocks~\cite{Bluvstein2022}. Blocks that require independent motion use different arrays.

\begin{quote}
\textbf{Constraint 3 (movement).} \emph{A trap carrying an atom moves on a minimum-jerk profile, at a speed of at most $v_\mathrm{max}$ and a peak acceleration of at most a fraction $\eta$ of the holding acceleration $a_\mathrm{hold}$.}
\end{quote}
\noindent The holding acceleration is the largest acceleration for which the trap provides a restoring force. For a Gaussian tweezer of depth $U_0$ and waist $w_0$ holding an atom of mass $m$,
\begin{equation}
    a_\mathrm{hold} = \frac{2U_0}{\sqrt{e}\,m w_0}.
\end{equation}
For a fixed trap geometry and wavelength, $a_\mathrm{hold}$ is proportional to the trapping power. A move over distance $L$ in time $T$ follows the minimum-jerk trajectory~\cite{CicaliTransport2025} $x(t) = L(10\tau^3 - 15\tau^4 + 6\tau^5)$ with $\tau = t/T$, whose peak acceleration is $(10/\sqrt{3})\,L/T^2$ and peak speed $(15/8)\,L/T$, with a constant-speed segment when the speed limit is reached (see panel 3(b) in Fig.~\ref{fig:arch-toplevel}). With the peak acceleration $a = \eta a_\mathrm{hold}$, the duration of a move is
\begin{equation}
  T(L) =
  \begin{cases}
    \sqrt{10L/(\sqrt{3}\,a)}, & L \le L^*,\\[2pt]
    L/v_\mathrm{max} + 7L^*/(8v_\mathrm{max}), & L > L^*,
  \end{cases}
  \label{eq:move-law}
\end{equation}
where $L^* = 128\,v_\mathrm{max}^2/(45\sqrt{3}\,a) \approx 1.64\,v_\mathrm{max}^2/a$ is the distance at which the peak speed reaches $v_\mathrm{max}$.

\begin{quote}
\textbf{Constraint 4 (handovers and ramps).} \emph{An atom is transferred between arrays by a handover, which is allowed only when the source and destination sites have the same position, power and velocity. Changing the power of a trap holding an atom requires a ramp of duration $t_\mathrm{ramp}$, during which the trap remains at rest.}
\end{quote}
\noindent We treat a handover as instantaneous. Since every ramp finishes before transport begins, each move takes place at fixed trap power and follows Eq.~\eqref{eq:move-law}. 

\begin{quote}
\textbf{Constraint 5 (site power).} \emph{The power at each site is the product of the weights of its two tones. A site holding an atom must have a power of at least $P_\mathrm{min}$. }
\end{quote}
\noindent The total power of an array is the sum over all illuminated sites, including empty sites created by the same tones.

\begin{quote}
\textbf{Constraint 6 (tones per axis).} \emph{Each axis of an array supports at most $N_\mathrm{tone}$ tones within a span of $N_\mathrm{tone}\ell$.}
\end{quote}
\noindent The tone count and array span are set by the deflector's time--bandwidth product.

\subsection{Zoned operations}
\label{sec:rules-operations}

Gates, readout, and reset are each restricted to a designated zone, a fixed region of the trapping plane. While a gate, readout, or reset operation is applied, all atoms in its zone remain at rest. Operations in other zones may overlap, provided that they respect the array constraints. The traps are held at the power specified for the operation, except for changes required by its internal protocol, such as switching off the tweezers during a Rydberg pulse.

\begin{table}[tbp]
\caption{Parameters of the hardware model and the values used for the surface-code memory of Secs.~\ref{sec:architecture} and~\ref{sec:schedule}.}
\label{tab:parameters}
\centering
\small
\renewcommand{\arraystretch}{1.15}
\begin{tabularx}{\columnwidth}{@{}l >{\raggedright\arraybackslash}X >{\raggedright\arraybackslash}p{2.8cm}@{}}
\toprule
Symbol & Meaning & This work \\
\midrule
$\ell$ & Minimum spacing of tones within an array & $3\,\mu\mathrm{m}$ \\
$r_\mathrm{CZ}$ & Gate distance and minimum distance between atoms & $2\,\mu\mathrm{m}$ \\
$N_\mathrm{tone}$ & Maximum number of tones per axis of an array & $150$ \\
$P_\mathrm{min}$ & Minimum power per site holding an atom, at $759\,\mathrm{nm}$ and $w_0=0.7\,\mu\mathrm{m}$ & $4\,\mathrm{mW}$ (static), $7.5\,\mathrm{mW}$ (transport) \\
$\eta$ & Peak acceleration as a fraction of the holding acceleration & $0.0765$ \\
$v_\mathrm{max}$ & Maximum speed of a trap carrying an atom & $1\,\mu\mathrm{m}/\mu\mathrm{s}$ \\
$t_\mathrm{ramp}$ & Duration of a trap-power ramp & $100\,\mu\mathrm{s}$ \\
\bottomrule
\end{tabularx}
\end{table}

\section{Theseus Architecture}
\label{sec:architecture}

In this section we present a concrete neutral-atom architecture for quantum memory using the hardware and operation model of Sec.~\ref{sec:rules}. We first describe the organization of the processor into cores and functional zones, and then specify the physical operations used during a service cycle.

\subsection{High-level design}
\label{sec:high-level-design}

Theseus is designed to service several stored logical patches using a small number of independently controlled tweezer arrays. The patches share an interaction zone and a state-preparation-and-measurement (SPAM) zone. The service rate depends on how rapidly a patch can be refreshed and returned to storage and how quickly the next set of atoms can be prepared.

Logical qubits are encoded in patches of atoms corresponding to the physical qubits of a quantum error-correcting code. These patches are maintained by memory-service units that we call \emph{cores}. Each core comprises a reservoir, a SPAM zone, an interaction zone, and a storage zone, arranged in a single strip as shown in Fig.~\ref{fig:arch-toplevel}(a). Multiple cores may be stacked within the same field of view and operated in parallel.

Most logical patches remain in the storage zone. When a patch is due to be serviced, it is transported to the interaction zone, where its physical data atoms are refreshed by a loss-detection unit (LDU) and a round of quantum error correction is performed.

Freshly prepared LDU atoms and syndrome ancillas are brought from the SPAM zone to the interaction zone. After teleportation and syndrome extraction, the previous data atoms and syndrome ancillas return to the SPAM zone for readout, while the replacement data atoms return to storage.

Fresh atoms are extracted from the reservoir in the background and brought to the SPAM zone. At the end of a service cycle, they are combined with the surviving measured data and syndrome-ancilla atoms. After imaging, these atoms are sorted, cooled, and reset to form the LDU and syndrome-ancilla set for the next service cycle.

The layout exploits the row-and-column structure of the AOD arrays to transport data and ancilla patches as blocks rather than moving their atoms individually. The resulting schedules are determined by the geometry of the blocks, the trapping power per site, and the number of independently controlled arrays.

\subsection{Physical implementation}
\label{sec:physical-architecture}

We propose a specific 2D implementation of Theseus with alkaline-earth-like atoms in optical tweezers~\cite{Jenkins2022,Ma2022Yboperations,Muniz2025}. Qubits are encoded in the nuclear spin of the $^1$S$_0$ ground state of $^{171}$Yb (Fig.~\ref{fig:arch-toplevel}(c)). This atom also contains a metastable $^3$P$_0$ clock state that can be used for coherent shelving and for Rydberg excitation.

The atoms are held in three independently controlled AOD tweezer arrays per core [Fig.~\ref{fig:arch-toplevel}(a)]. The first, which we call the \emph{garden}, is operated quasi-statically and primarily holds stored data patches. The second, the \emph{claw}, is used for dynamic rearrangement, sorting and transport. The third, the \emph{reservoir claw}, captures fresh atoms from the reservoir gas, brings them to the SPAM zone, and holds them together with the atoms to be read out during imaging, until they are sorted.

We arrange the AODs in grids of at least $\ell=3\,\mu\mathrm{m}$ lattice spacing, slightly above the minimum imposed by optical considerations~\cite{endres2016atom}.
The garden AOD covers the SPAM, interaction and storage zones and consists of rows called \emph{storage lanes}, separated by $2\ell=6\,\mu\mathrm{m}$ vertical spacing; the empty rows in-between are used as \emph{shuttle lanes} so that transported atoms remain separated from stationary atoms.
Atoms are transported by transferring them from the garden or reservoir claw to the claw, moving them to their destination through the shuttle lanes, and transferring them to the destination array. Handovers, trap-depth changes, and movement trajectories follow the model of Sec.~\ref{sec:transport-model}.

Two-qubit gates use a transfer of the ground-state qubit into the $^3$P$_0$ clock state and back, which we call \emph{shelving}. It is driven by a highly focused narrow-linewidth laser beam running through an AOD, which addresses sites selectively (barring AOD constraints). The interaction zone supports two types of local single-qubit gates: $R_X(\phi)$ and $R_Z(\phi)$. The $R_X$ rotation is achieved through a Raman transition detuned from the $^3$P$_1$ state, also addressed through an AOD. The $R_Z$ rotation requires shelving the atoms in the clock state, applying a Stark shift to one of the nuclear-spin states, and unshelving them. For our QEC and LDU cycles, this operation can be combined with the CZ gates, so no additional shelving pulses are necessary.

Two-qubit gates happen in the interaction zone and follow the gate architecture of Ref.~\cite{Muniz2025gates}, in which only the metastable $^3$P$_0$ clock state couples to the Rydberg laser. To implement a CZ gate on a given pair of atoms requires first bringing them to the required distance ($r_\mathrm{CZ}$) below the Rydberg blockade radius and then following four steps: (i) shelve both atoms; (ii) apply a Rydberg pulse; (iii) apply an $R_Z$ rotation; (iv) unshelve them. The Rydberg laser beam is directed along the $y$ direction and addresses the full interaction zone. Only shelved atoms couple to the Rydberg light, which makes the gate selective.

Readout is implemented in the SPAM zone through spin-selective fluorescence on the narrow $^1$S$_0$--$^3$P$_1$ line in two images~\cite{Norcia2023,Huie2023}. In the first image only atoms in $\ket{1}$ fluoresce. An optical-pumping pulse then transfers $\ket{0}$ to $\ket{1}$, and in the second image every remaining atom fluoresces. This allows one to distinguish states 0, 1 and loss. Atoms in $\ket{1}$ are imaged twice and atoms in $\ket{0}$ only once; the heating of the readout loses $(5.5\pm1.7)\times10^{-4}$ of the atoms in either state (Appendix~\ref{app:noise_model_details}). A cooling beam is applied after readout which also optically pumps the atoms into a fixed spin state. We assume that a light-shield beam protects the stored patches from photons scattered during imaging and cooling~\cite{Norcia2023}, described further in Appendix~\ref{app:physical}.

The three arrays of a core have at most $N_\mathrm{tone}=150$ tones per axis, compatible with commercially available deflectors. The core uses two trap powers: stored atoms and atoms being imaged are held at $4\,\mathrm{mW}$ per site ($U_0/k_B = 220\,\mu\mathrm{K}$ in a $759\,\mathrm{nm}$ tweezer of waist $w_0 = 0.7\,\mu\mathrm{m}$), and every site that moves or holds an atom during a gate, the sort or the reset at $7.5\,\mathrm{mW}$ ($412\,\mu\mathrm{K}$), at every code distance.

The durations and error channels of these operations follow from atomic simulations at one physical operating point, specified in Appendix~\ref{app:physical}.

\section{Operation}
\label{sec:schedule}

We now instantiate Theseus specifically for the rotated surface code and construct a complete service cycle. A core services its stored logical patches one at a time in a fixed cyclic order. We use \emph{service cycle} for the operations performed on one patch, including physical-qubit refresh, syndrome extraction, and transport between the storage and interaction zones.

The schedule repeats independently of the QEC measurement outcomes, which affect the Pauli frame but not the sequence of physical operations. A shortage of prepared atoms is discussed separately in Sec.~\ref{sec:balance}. We first specify the surface-code layout, then describe the loss-detection and syndrome-extraction circuits and their complete movement schedule. The runtime of the resulting service cycle is evaluated in Sec.~\ref{sec:runtime}.

\subsection{Rotated surface code instantiation}
\label{sec:patch-geometry}

\begin{figure}[tbp]
\centering
\includegraphics[width=\columnwidth]{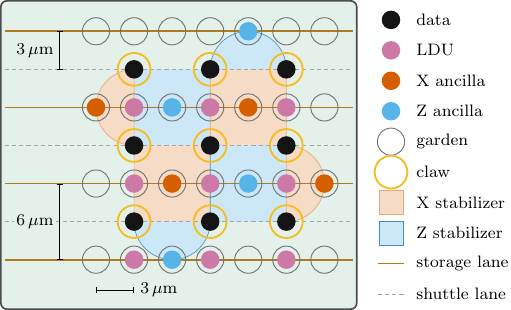}
\caption{The layout for the rotated surface code inside the interaction zone, drawn for $d=3$. The layout consists of a data patch of $d^2$ data atoms (black) on the $6\,\mu$m grid and an ancilla patch, which contains the $d^2$ LDU atoms (pink) and the $d^2{-}1$ syndrome ancillas (orange/blue for X/Z ancillas). The X and Z stabilizers are drawn underneath, with the data atoms on their corners.}
\label{fig:combined-patch}
\end{figure}

We instantiate Theseus using the distance-$d$ rotated surface code~\cite{fowlerSurfaceCodesPractical2012,Tomita2014rotatedsc}. A data patch contains $d^2$ atoms arranged on the $6\,\mu\mathrm{m}$ sub-lattice. Syndrome extraction requires $d^2-1$ ancilla atoms and the LDU requires another $d^2$ atoms, which are combined into a single \emph{ancilla patch}. During servicing, the data and ancilla patches are brought into the interaction zone. The combined configuration fits inside the $(2d+1)\times(2d+1)$ interaction zone, as shown in Fig.~\ref{fig:combined-patch}.

Since only the data patch persists between service cycles, an idle patch can be compressed horizontally to the $3\,\mu\mathrm{m}$ lattice spacing while keeping the shuttle rows unoccupied, so that each patch occupies a slot of $3d\,\mu\mathrm{m}$, with no empty column between neighbouring patches. The reservoir has a fixed width of $100\,\mu\mathrm{m}$, and the SPAM region together with the interaction zone occupies $12d+6\,\mu\mathrm{m}$. A core holding $n$ patches is therefore
\begin{equation}
\label{eq:storage_width}
 w = 106 + 12d + 3dn\ \mu\mathrm{m}
\end{equation}
wide, of which the garden spans $4d+2+dn\le N_\mathrm{tone}$ columns across $d+1$ rows.
The maximal number of patches the garden can hold in the storage zone is $n_\mathrm{max}=\lfloor(N_\mathrm{tone}-4d-2)/d\rfloor$, resulting in $9$ patches at $d=11$.

\subsection{Teleportation-based loss-detection unit}
\label{sec:ldu}

\begin{figure}[tbp]
\centering
\begin{quantikz}[row sep=0.6cm, column sep=0.5cm]
  \lstick{fresh $\ket{0}$}   & \gate{H} & \ctrl{1}  & \gate{H} & \qw      & \rstick{(next data)} \\
  \lstick{data $\ket{\psi}$} & \qw      & \ctrl{-1} & \gate{H} & \meter{} &
\end{quantikz}
\caption{Single-atom teleportation-based LDU~\cite{Chow2024}, drawn with the native CZ gate based on Ref.~\cite{Perrin2025}. A fresh atom prepared in $\ket{+}$ is entangled with the data atom through a single CZ; Hadamards then return the fresh atom to the computational basis and rotate the data atom for an $X$-basis readout, implemented as a $Z$-basis measurement. The outcome is $0$ or $1$ with equal probability, independent of $\ket{\psi}$: outcome $0$ leaves the fresh atom in $\ket{\psi}$, outcome $1$ in $Z\ket{\psi}$.}
\label{fig:ldu-circuit}
\end{figure}
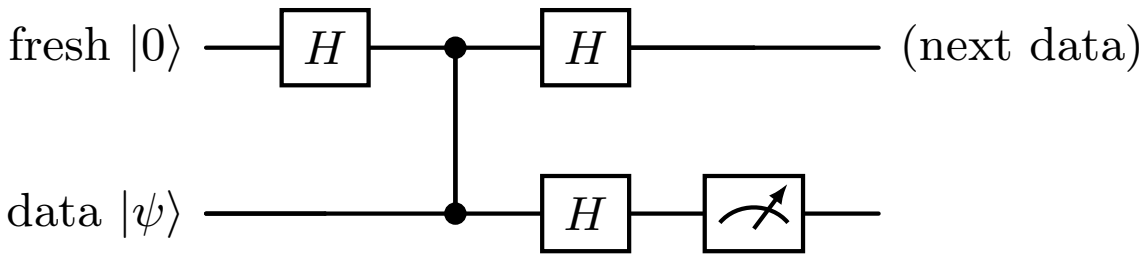

A key challenge for neutral-atom processors is the loss of atoms during operation. Data atoms are particularly vulnerable because, unlike syndrome ancillas, they would need to remain in the register for many error-correction cycles. Theseus replaces them using a teleportation-based loss-detection unit (LDU)~\cite{Chow2024,Perrin2025}, see Fig.~\ref{fig:ldu-circuit}. The LDU transfers the state of each data qubit to a freshly prepared atom and measures the previous data atom, thereby detecting whether it was present or lost. Applied across the patch, this procedure replaces every physical data atom during each service cycle.

\subsection{Syndrome extraction}
\label{sec:qec}

The order of the data--ancilla interactions is chosen to avoid distance-reducing hook errors~\cite{ORourkeHooks2025,Tomita2014rotatedsc}. Directions refer to the data qubit as seen from the syndrome ancilla in Fig. 2, with north (N) up, east (E) right, south (S) down and west (W) left. The $X$-type ancillas follow the order $\mathrm{NE},\ \mathrm{SE},\ \mathrm{NW},\ \mathrm{SW}$, while the $Z$-type ancillas follow $\mathrm{NE},\ \mathrm{NW},\ \mathrm{SE},\ \mathrm{SW}$.

The claw moves the data patch as one rigid block, so each layer can bring the data to the ancillas from only one direction. Because the two stabiliser types require different second interactions, the southeast step is therefore split into two layers. The resulting five-layer schedule is
\begin{equation}
(\text{NE},\text{NE}),\;\,
(\text{SE},\,\cdot\,),\;\,
(\text{NW},\text{NW}),\;\,
(\,\cdot\,,\text{SE}),\;\,
(\text{SW},\text{SW}),
\label{eq:qecschedule}
\end{equation}
where the two entries denote the direction of the interacting data qubit seen from the $X$- and $Z$-type syndrome ancillas, respectively, and $\cdot$ denotes no interaction in that layer.
Between layers, Hadamard gates are applied where necessary.

\subsection{Interaction zone QEC and LDU choreography}
\label{sec:inzone}

\begin{figure*}[tbp]
\centering
 \includegraphics[width=0.8\textwidth]{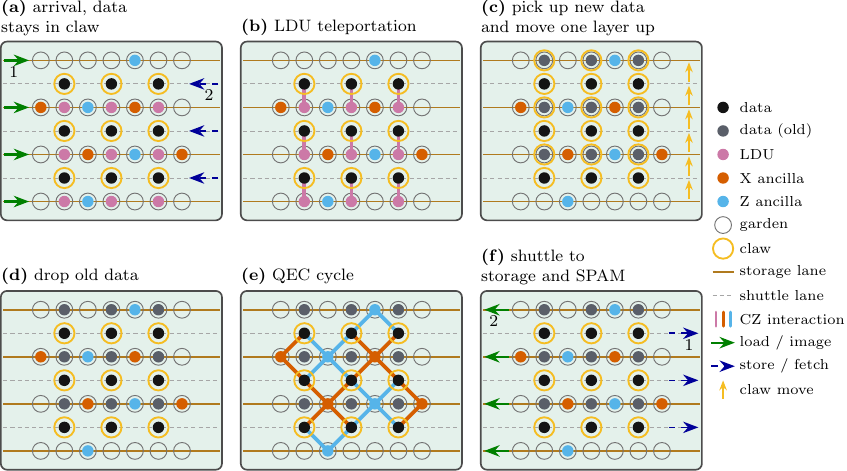}
\caption{Interaction zone LDU + QEC choreography, step by step on a $d=3$  rotated surface code patch.
 See Fig.~\ref{fig:combined-patch} for distance markers. \textbf{(a)}~First the fresh LDU and the syndrome ancillas arrive from the SPAM zone, then the data atoms are shuttled from storage. The data atoms stay in the claw. \textbf{(b)}~The LDU teleportation CZ (vertical links) runs on each data--LDU pair. \textbf{(c)}~LDU and data atoms swap roles (LDU to data, and data to old data). Pick up new data atoms and lift both new and old data by one $3\,\mu$m step. \textbf{(d)}~Drop the old data into the garden AOD. \textbf{(e)}~Run the QEC CZ cycle against the new data. \textbf{(f)}~First shuttle data back to storage, then pick up the old data and the syndrome ancillas and shuttle them to SPAM for imaging.}
\label{fig:epsilon-order}
\end{figure*}

The preceding ingredients must now be embedded in the constrained motion of the garden and claw arrays in Theseus. Figure~\ref{fig:epsilon-order} illustrates the complete in-zone choreography for a $d=3$ patch as an example.

Every CZ is applied to a pair of atoms oriented along $y$ at $r_{CZ}=2\,\mu\text{m}$ distance; for this, the atom patch is temporarily shifted away from the standard grid and returned back to it after the interacting gates have been applied.

Animations of the complete service cycle, rendered with AtomDance~\cite{AtomDance}, are provided as Supplemental Material.
Table~\ref{tab:moveorder} in Appendix~\ref{app:schedule} lists every step of the service cycle with the role of each array and its duration.

\subsection{Atom balance and steady-state operation}
\label{sec:balance}

For the service cycle to repeat indefinitely, the SPAM zone must provide the
LDU and syndrome-ancilla atoms of the next round. They come from two sources:
\begin{itemize}
    \item \emph{Recycled atoms.} The previous round leaves at most $2d^2-1$
    measured data and syndrome-ancilla atoms. Each is still trapped after
    imaging with probability $p_s$, giving an expected recycled population of ${(2d^2-1)\,p_s}$. 

    \item \emph{Fresh atoms.} The reservoir supplies approximately
    $2p_{\mathrm{ex}}d^2$ additional atoms per round, where $p_{\mathrm{ex}}$
    is the extraction probability. They are imaged together with the recycled
    atoms and sorted into a new ancilla patch.
\end{itemize}

Steady-state operation requires the sorted supply to meet the demand of the
next cycle,
\begin{equation}
  \underbrace{\bigl(2d^2(1+p_{\mathrm{ex}})-1\bigr)p_s}_{\text{sorted supply}}
  \geq
  \underbrace{2d^2-1}_{\text{demand}},
  \label{eq:steady-state}
\end{equation}
which for large $d$ reduces to
\begin{equation}
  p_s(1+p_{\mathrm{ex}})\geq 1.
  \label{eq:breakeven-simple}
\end{equation}
For $p_{\mathrm{ex}}=0.5$ the break-even survival is $p_s^{\min}=2/3$, well
below the $p_s>0.9$ of fast imaging~\cite{Falconi2025}.

This condition holds on average, but the sort works column by column: each column is squeezed onto its own sites for the next round, and surplus atoms are discarded. A column that comes up short is heralded by the image before the sort and is topped up with spare atoms from a neighbouring column. Assuming independent extraction and survival events and approximately equal column populations, we estimate that for $p_s=0.9$ and $p_{\mathrm{ex}}=0.5$, fewer than $0.6$ atoms per cycle require redistribution on average for all distances studied. Allowing two additional sequential single-site moves per missing atom gives an estimated overhead below $0.1\,\mathrm{ms}$ per cycle on average. We neglect this contribution in the runtime model. If no neighbour can spare enough, the resulting hole becomes a located erasure for the LDU, or new atoms from the reservoir are re-extracted and re-imaged, shifting the start of the next cycle.

\subsection{Trap power}
\label{sec:power}
With the whole operation cycle defined, we can estimate the peak laser power usage of the three AODs of the core. The static garden AOD spans the whole core, but operates its traps at different powers. The traps in storage are operated at $4\,\mathrm{mW}$ per site, while the traps in the interaction and SPAM zones are operated at $7.5\,\mathrm{mW}$. The traps in the interaction and SPAM zones are never turned on at the same time, so only one of them contributes to the peak power usage. Their contribution is therefore determined by the number of trap sites in the interaction zone, which holds the combined LDU and syndrome ancilla patch, $(2d+1)(d+1)$ trap sites at $7.5\,\mathrm{mW}$ for a distance-$d$ code. The storage sites on the other hand match the number of data atoms in storage plus the extra leftover row due to the interaction zone being one row taller. This yields $d(d+1)n_\mathrm{max}$ trap sites, all at $4\,\mathrm{mW}$ except the $d(d+1)$ sites of the patch about to be serviced, which the garden raises to $7.5\,\mathrm{mW}$ before the claw fetches it (Appendix~\ref{app:schedule}).

Both the dynamic claws are operated at $7.5\,\mathrm{mW}$, so their power usage is determined by the maximal number of trap sites generated through the service cycle. The largest number of traps for the claw happens when it carries the LDU + syndrome ancilla patch from the SPAM zone, which for a distance $d$ code is $(2d+1)(d+1)$ trap sites. The reservoir claw operates in parallel to the service cycle and has the same peak power usage as the claw. During sorting, the garden traps of the SPAM zone are switched off, reducing the simultaneous power demand.

Summing the individual peak power requirements gives a conservative upper bound on the instantaneous trapping power of a memory core,
\begin{equation}
\begin{split}
     P_\mathrm{core} =& d(d+1)\,\bigl[4\,(n_\mathrm{max}-1)+7.5\bigr]\,\mathrm{mW} \\
     &+ (2d+1)(d+1)\,(3\times7.5)\,\mathrm{mW}.
  \label{eq:core-power} 
\end{split}
\end{equation}
The power usage for different distances is given in Table~\ref{tab:power}. Storage traps account for the largest share of this budget, from $78\%$ at $d=3$ to $46\%$ at $d=11$. If cores are stacked, the top row of the garden could be shared with the core above (Fig.~\ref{fig:arch-toplevel}(a)), further reducing the power required per core. Not counted are the clock light of the \textsf{CZ} gates, about $0.17\,\mathrm{W}$ at $578\,\mathrm{nm}$, and the light shield of the storage zone at $0.1$--$1.2\,\mathrm{W}$ (Appendix~\ref{app:physical}).

\begin{table}[tbp]
\caption{Upper bound on the peak trapping power of a full core at the atoms, in W, from Eq.~\eqref{eq:core-power}. Totals are rounded after summation. $n_\mathrm{max} = (45,25,17,12,9)$ for $d=(3,5,7,9,11)$, respectively.}
\label{tab:power}
\centering
\small
\renewcommand{\arraystretch}{1.1}
\setlength{\tabcolsep}{5pt}
\begin{tabular}{@{}lrrrrr@{}}
\toprule
\(d\) & 3 & 5 & 7 & 9 & 11 \\
\midrule
Claw& 0.2 & 0.5 & 0.9 & 1.4 & 2.1 \\
Reservoir claw & 0.2 & 0.5 & 0.9 & 1.4 & 2.1 \\
SPAM/interaction-zone traps& 0.2 & 0.5 & 0.9 & 1.4 & 2.1 \\
Storage zone traps & 2.2 & 3.1 & 4.0 & 4.6 & 5.2 \\
Total, \(P_\mathrm{core}\) & 2.8 & 4.6 & 6.7 & 8.9 & 11.4 \\
\bottomrule
\end{tabular}
\end{table}

\section{Runtime}
\label{sec:runtime}
In the previous section we constructed the LDU and syndrome extraction cycle for a single logical patch. We now derive the wall-clock time required to execute this schedule, including gates, transport, imaging, sorting, and atom rearrangement.

\begin{table*}[tbp]
\centering
\small
\renewcommand{\arraystretch}{1.15}
\begin{tabular}{@{}lllp{7.8cm}@{}}
\toprule
\textbf{Operation} & \textbf{Zone} & \textbf{Duration} & \textbf{Role} \\
\midrule
Hadamard & Interaction & $0.5\,\mu\mathrm{s}$/shot & One shot of the Raman beams on a tone grid of sites (the $R_Z$ rotation required can be absorbed by the \textsf{CZ} light-shift pulse in this work); a Hadamard layer during refresh and syndrome extraction takes one to three shots, $16$ per service cycle. \\
\textsf{CZ} & Interaction & $2.5\,\mu\mathrm{s}$/pair & Physical \textsf{CZ} gate on one pair: shelving, Rydberg pulse, light-shift pulse and unshelving. \\
Image & SPAM & $750\,\mu\mathrm{s}$ & State-resolved imaging and atom-occupancy detection. \\
Handover & any & $0$ & Transfers a block of atoms between two AOD arrays, between coinciding sites of equal power. \\
Ramp & any & $100\,\mu\mathrm{s}$ & Changes the power of an occupied site between $4$ and $7.5\,\mathrm{mW}$; four per service cycle, two of them on the critical path. \\
Shuttle & any & \begin{tabular}[t]{@{}l@{}}$\sqrt{10L/(\sqrt{3}\,a)}$ or\\ $L/v_{\text{max}} + 7L^*/(8v_{\text{max}})$\end{tabular} & Translation of a data or ancilla block with a minimum-jerk profile (rigid, except the storage shuttle, which changes the pitch between $3$ and $6\,\mu\mathrm{m}$ and is timed by the farthest atom), Eq.~\eqref{eq:move-law}; the second form for $L > L^* = 0.62\,\mathrm{mm}$, once the speed reaches its cap $v_{\text{max}} = 1\,\mu\mathrm{m}/\mu\mathrm{s}$. \\
Sorting & SPAM & $\sqrt{10L/(\sqrt{3}\,a)}$/column, $L=3\,\mu\mathrm{m}$ & Rearranges one column of available atoms when assembling the next fresh blocks. \\
Reset & SPAM & $500\,\mu\mathrm{s}$ & Cools the sorted atoms and pumps them into $\ket{1}$. \\
\bottomrule
\end{tabular}
\caption{The timing of physical operations used in one Theseus service cycle.}
\label{tab:isa}
\end{table*}

\subsection{Runtime model}
\label{sec:runtime-model}

\begin{figure}[tbp]
\centering
\includegraphics[width=\columnwidth]{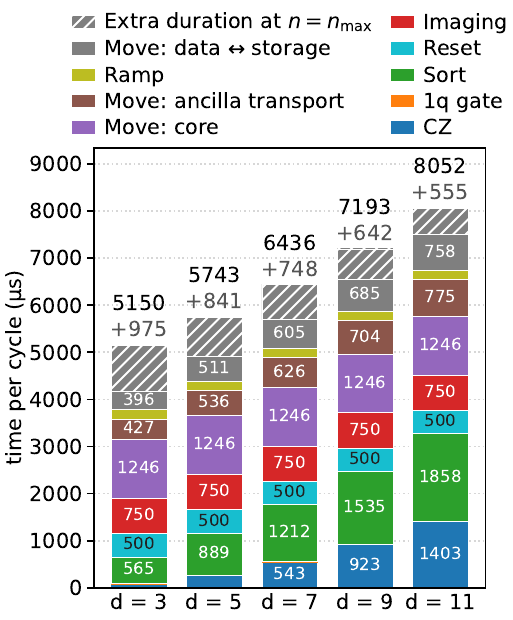}
\caption{Breakdown of the service-cycle duration. Equation~\eqref{eq:costmodel} reproduces the full height of the bars. The solid part of each bar is the cycle when there is only one patch in the storage zone, $n=1$ in Eq.~\eqref{eq:lstore}. The hatched top is the extra duration of the core if it were completely filled , $n=n_\mathrm{max}$. Only storage shuttle is affected by the number of patches in the storage zone. For $d=3-11$ there are $n_\mathrm{max}=45$, $25$, $17$, $12$ and $9$ patches in storage, respectively. Values are in $\mu\mathrm{s}$, rounded individually. Above each bar are the total for a full core, while the hatched increment is indicated by the gray term. Sort is the SPAM-zone sort, Reset the cooling and reset that follow it, and Ramp the two trap-depth ramps around the image.}
\label{fig:cycle}
\end{figure}

A central metric in the Theseus architecture is the wall-clock duration of a single LDU + QEC servicing round, denoted $t_\text{cycle}$. The runtime is calculated from the schedule of Sec.~\ref{sec:schedule}, using the geometric layout defined in Sec.~\ref{sec:patch-geometry} and the operation durations of Table~\ref{tab:isa}. The steps of the schedule run one after another, so $t_\text{cycle}$ is the sum of their durations. Reservoir loading, including the transfer of the extracted atoms to the SPAM zone, runs on the reservoir claw while it is free, from the reset to the data return (steps 12 and 1--6 of Table~\ref{tab:moveorder}). This window lasts at least $2.4\,\mathrm{ms}$ ($d=3$, $n=1$) and the trip to the reservoir and back, $100\,\mu\mathrm{m}$ each way, takes $0.9\,\mathrm{ms}$, so loading does not add to the cycle time as long as the capture takes less than $1.5\,\mathrm{ms}$. In Fig.~\ref{fig:cycle} we show how different operations contribute to the total runtime for $d=3$ to $d=11$, for a full core of $n_\mathrm{max}$ patches (full bar) and for the patch nearest to the interaction zone (bar without the hatched gray part).

Almost every step of the cycle depends only on the code distance. The exception is the transport of the data patch to and from its storage slot. A parked patch occupies a slot of $3d\,\mu\mathrm{m}$, and we number the slots $j = 1,\dots,n$ from the interaction zone, so the patch in slot $j$ crosses $j-1$ other slots. Since not every atom travels the same distance in a move, we time the move by the atom that travels farthest and apply its distance to the whole patch. The atom closest to the interaction zone crosses the $6(d-1)\,\mu\mathrm{m}$ span of the patch inside the interaction zone, another $3\,\mu\mathrm{m}$ for the trailing ancilla column and the $3\,\mu\mathrm{m}$ gap between zones. Each patch returns to its own slot, so we evaluate the shuttle in the mean slot over the $n$ patches. If $n>n_{\text{max}}$, any surplus patches will be stored in expansion cores with their own claw and garden. The travel time of patches outside the core through the expansion cores is amortized with the service cycle, and only the trip through the memory core itself adds to the shuttle time. Therefore, a patch outside the core crosses all $n_{\text{max}}$ slots of the core, traveling an average storage-to-interaction distance of 
\begin{equation}
\begin{split}
  L(d,n) ={}& \bigl[3d\,\bar{s}(n)+6d\bigr] \,\mu\mathrm{m}, \\
  \bar{s}(n) ={}& \frac{1}{n}\sum_{j=1}^{n}\min(j-1,\,n_\mathrm{max}).
  \label{eq:lstore}
\end{split}
\end{equation}
$L$ stays below the distance at which the tweezer reaches max velocity, $L^*$, and we are always in an acceleration-dominated regime. The shuttle duration therefore follows from the first term in Eq.~\eqref{eq:move-law},
\begin{equation}
    t_{\text{storage}} = 2 T(L(d,n)).
    \label{eq:storage_shuttle}
\end{equation}
Under this transport model the peak acceleration of a move is $\eta\,a_\mathrm{hold}$, where $a_\mathrm{hold}$ is the holding acceleration of a $759\,\mathrm{nm}$ tweezer of waist $w_0 = 0.7\,\mu\mathrm{m}$, which is linear in power. We take $\eta = 0.0765$, so that $a = \eta\,a_\mathrm{hold} \equiv \kappa P_\mathrm{site}$ with $\kappa = 36.1\,g/\mathrm{mW}$ and $a = 271\,g$ at $P_\mathrm{site} = 7.5\,\mathrm{mW}$ ($a_\mathrm{hold} = 3540\,g$ for $U_0/k_B = 412\,\mu\mathrm{K}$).

For sorting we neglect the additional redistribution time estimated in Sec.~\ref{sec:balance}, and we take the largest displacement within a column to be one lattice step, $L = 3\,\mu\mathrm{m}$. The $2d+1$ columns of the SPAM zone are sorted one after another, where the moves are also limited by acceleration, so by Eq.~\eqref{eq:move-law} we have 
\begin{equation}
t_{\mathrm{sort}}(d)
= (2d+1)T(3) ,
\label{eq:tsort}
\end{equation}
which grows linearly with $d$.

\subsection{Scaling with code distance}
\label{sec:scaling}

The cycle time of Fig.~\ref{fig:cycle} grows almost linearly with $d$. At small $d$ the cycle is dominated by tasks with a fixed duration, while the sorting and the \textsf{CZ} gates carry the growth at larger $d$.

The service cycle contains $5d^2-4d$ \textsf{CZ} gates, $d^2$ from the LDU and $4d(d-1)$ from QEC. The \textsf{CZ} gates are run serially because it improves the calibration and speed of the shelving operation. This means that the runtime contribution also scales as $d^2$. With better calibration of the interaction zone one could perform column-parallel execution, which would reduce this contribution to $\mathcal{O}(d)$. Notice however that in the regime considered the gates runtime is smaller or similar to other contributions, despite the $d^2$ scaling.

Imaging, cooling, the Hadamard layers ($16$ shots of $0.5\,\mu\mathrm{s}$) and the ramps act on whole blocks of atoms at once, so they take the same time at every $d$. In addition, all in-zone moves and some lane shifts have fixed lengths and durations at every $d$. All of these contributions sum up to $t_\mathrm{fix} = 2704\,\mu\mathrm{s}$.

The bars of Fig.~\ref{fig:cycle} can therefore be written in a closed form,
\begin{equation}
\begin{split}
&t_\text{cycle}(d,n) = t_\mathrm{fix}
 + \underbrace{(5d^2-4d)\,t_\mathrm{CZ}}_{\text{\textsf{CZ} gates}} \\
&\quad+ \underbrace{2\,T\big(L(d,n)\big)}_{\substack{\text{storage shuttle}\\ \text{Eq.~\eqref{eq:storage_shuttle}}}}
 + \underbrace{2\,T(6d+3)}_{\substack{\text{SPAM shuttle}}}
 + \underbrace{(2d+1)\,T(3)}_{\text{sort, Eq.~\eqref{eq:tsort}}},
\end{split}
\label{eq:costmodel}
\end{equation}
where $t_\mathrm{CZ}=2.5\,\mu\mathrm{s}$ and $T(L)$ is the duration of a move of length $L$  given by Eq.~\eqref{eq:move-law}. The data patch is shuttled to its storage slot and back over $L(d,n)$ of Eq.~\eqref{eq:lstore}. The fresh ancilla patch fetch from SPAM and the atoms to be measured each travel $6d +3\,\mu\mathrm{m}$ between the SPAM and interaction zones. Notice that in the acceleration-dominated regime $T(L)\propto \sqrt{L}$ and that $L(d,n)\propto d$, so SPAM and storage shuttle time scale as $\sim\sqrt{d}$.

Each patch is serviced once every $n\,t_\mathrm{cycle}(d,n)$, and between two of its own services it waits in storage for
\begin{equation}
  T_\mathrm{idle}(d,n) = (n-1)\,t_\mathrm{cycle}(d,n).
  \label{eq:tidle}
\end{equation}
Both the number of other services and the duration of each grow with $n$. Once further patches sit in memory expansion cores, the duration of $t_\mathrm{cycle}$ saturates, so $T_\mathrm{idle}$ grows linearly at large $n$.

\section{Simulation}
\label{sec:ler}

In this section we introduce our realistic noise model based on atomic simulations and quantify the performance of a surface code patch on the Theseus architecture under this model.

\subsection{Noise model}
\label{sec:noisemodel}
We begin with a detailed and realistic noise model of the Theseus architecture in which every instruction of Sec.~\ref{sec:schedule} carries both a duration (Table~\ref{tab:isa}) and an error channel. Error channels here refer to both Kraus channels and atom loss channels. 

The gate, readout and reset error channels are derived from atomic simulations with AtomTwin~\cite{whitlock2026} (Table~\ref{tab:provenance} in Appendix~\ref{app:physical}). The idle channels are experimentally motivated targets, and the ramp and move losses are AtomTwin transport estimates (Appendix~\ref{app:physical}).

As a result, a round is translated to a noisy circuit that we can sample and decode to evaluate the logical error rate of the surface code patches. To make the simulations scalable, Kraus channels are approximated to Pauli channels through Pauli twirling~\cite{kern2005,wallman2016} and atom loss channels are modelled as separate channels applied after the Kraus operators~\cite{pecorari2026loss}.  All simulations are performed with Clifft~\cite{Clifft}, a fast near-Clifford simulator that can emulate atom loss efficiently. The full noise model used for the logical error rate simulations is detailed in Table~\ref{tab:noise-model}. When AtomTwin simulations indicate state-dependent loss, we averaged the loss and applied it uniformly on Clifft. It would be possible to use this information for decoding, but we defer this to future work. Idle channels, whether loss or Kraus, are scaled by the durations that the schedule assigns, so that wait time induces an error like any other operation in Theseus.

\begin{table*}[tbp]
\centering
\small
\renewcommand{\arraystretch}{1.35}
\begin{tabularx}{\textwidth}{@{}p{2.3cm} >{\raggedright\arraybackslash}X >{\raggedright\arraybackslash}X@{}}
\toprule
Operation & Pauli channel & Loss channel \\
\midrule
Idle & $p_Z = \frac{1-e^{-(t/T_2^*)^2}}{2}$, $T_2^* = 10\,$s & $p_\text{loss} = 1-e^{-t/\tau_\mathrm{vac}}$, $\tau_\mathrm{vac} = 50\,$s \\
Move & none & $p_\text{loss} = 10^{-5}$, independent of distance \\
Ramp & none & $p_\text{loss} = 10^{-4}$ per ramp; handovers between traps of equal depth carry no error \\
Single-qubit gate & $p_X = 6.8\times10^{-5}$, $p_Y = 1.1\times10^{-4}$, $p_Z = 1.1\times10^{-4}$ & none \\
Single-qubit gate crosstalk & $p_X = 3.6\times10^{-6}$, $p_Y = 2.2\times10^{-4}$, $p_Z = 8.5\times10^{-7}$ on each nearest neighbour ($3\,\mu$m) of a driven atom, once per driven neighbour & none \\
\textsf{CZ} & $p_{ZI} = 5.4\times10^{-4}$, $p_{IZ} = 4.8\times10^{-4}$, $p_{ZZ} = 1.6\times10^{-4}$, $p_{XI} = p_{YI} = p_{IX} = p_{IY} = 4.7\times10^{-5}$; the other eight terms below $10^{-8}$ & $p_\text{loss} = 1.2\times10^{-3}$ leakage per atom, independent of the Pauli channel \\
Imaging & $0 \leftrightarrow 1$ misassignment $p_X = 1.05\times10^{-3}$ & \mbox{$p_\text{loss} = 1.8\times10^{-4}$ present atom read as lost;} lost atom never read as $0$ or $1$ \\
Reset & none & $p_\text{loss} = 5.5\times10^{-4}$ per atom (heating in the preceding readout, averaged over states) \\
\bottomrule
\end{tabularx}
\caption{Error model used in the simulations. Each channel acts on every atom involved in the operation, the crosstalk channel on the nearest neighbours of a driven atom, and the idle channels on every atom that waits for a time $t$; ``none'' means the operation carries no error of that type. Every loss is detected at the following imaging step.}
\label{tab:noise-model}
\end{table*}

\begin{figure}
    \centering
    \includegraphics[width=\columnwidth]{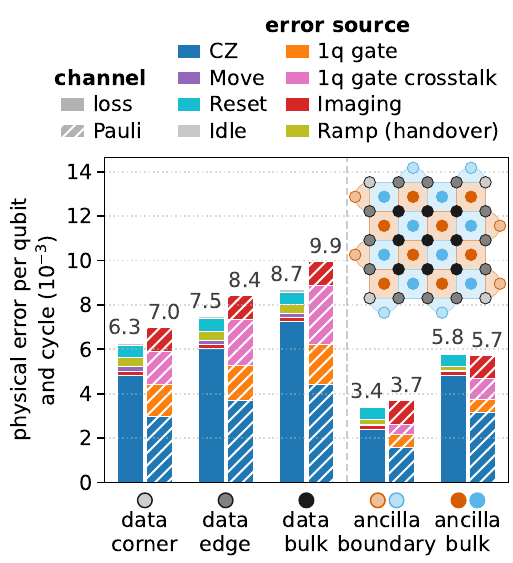}
    \caption{Noise budget of the Theseus noise model. Physical error probabilities per qubit and cycle, for a single patch at distance $d=5$. Qubits are grouped by type (see the inset): data qubits in a corner, on an edge or in the bulk of the patch (involved respectively in two, three or four stabilizers), and stabilizer ancillas on the boundary (weight two) or in the bulk (weight four). For each type, the left bar (solid) is the cumulative probability over the various loss channels and the right bar (hatched) the cumulative Pauli error probability, each summed over the noise channels acting on the qubit and stacked by error source; the number above each bar is its total. Idle noise refers to idling during QEC operation; idling between services is not included.}
    \label{fig:noisebudget}
\end{figure}

The noise budget for a single patch ($n=1$) at code distance $d=5$ is shown in Fig.~\ref{fig:noisebudget}, separated into the different types of qubit in the surface code. It is largely independent of the code distance, apart from the idling noise that accumulates while gates are applied serially. However, idle errors are negligible at $n = 1$ and for the code distance considered in the manuscript. A data qubit counts both atoms that hold it during the round, the outgoing atom and its LDU replacement, so its CZ share includes the teleportation CZ.  A CZ Pauli error is applied only to qubits participating in the CZ interaction.  Loss makes up about half of the physical error of every qubit type, and the CZ is the largest error source in both channels.

\subsection{Logical error rate}
\label{sec:logicalerrorrate}

We now evaluate the logical performance of a single surface code patch using the noise model.

\subsubsection{Loss-aware decoding}
\label{sec:decoding}

We decode the syndromes using the loss-aware decoder of Ref.~\cite{Perrin2025}, which we briefly describe here. Related approaches exploit delayed information about atom loss~\cite{BaranesLoss2026}. The standard approach constructs a detector error model (DEM) by activating every Pauli error mechanism of the circuit independently and recording, for each of them, the set of stabilisers it flips together with its probability of occurrence~\cite{Stim}.

The loss-aware decoder extends this construction with the information provided by the LDU. At each round, an LDU is applied and the measurement of the old data qubit indicates whether a loss has occurred. Upon detection, the DEM is augmented with the loss mechanisms that could have produced the loss: each candidate loss location generates its own DEM, weighted by the probability that the loss occurred at that location, conditioned on its detection. The resulting DEM is then passed to a minimum-weight perfect matching (MWPM) decoder~\cite{Higgott2025sparseblossom}, the standard choice for the surface code, which decodes the syndromes extracted over the QEC rounds.

\subsubsection{Performance}
\label{sec:performance}

\begin{figure}
    \centering
    \includegraphics[width=\columnwidth]{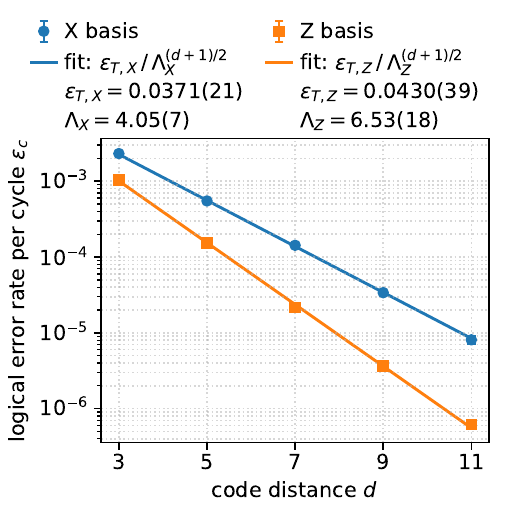}
    \caption{Logical error rate per cycle $\varepsilon_{c,B}$ of a single surface code patch as a function of the code distance $d$, under the noise model of Table~\ref{tab:noise-model} in both bases $B=X,Z$. The logical qubit undergoes $d$ error-correction cycles (including LDU). The logical error rate per cycle is then computed using Eq.~\eqref{eq:lerpercycle}. Syndromes are decoded with the loss-aware MWPM decoder of Sec.~\ref{sec:decoding}. The solid lines are fits using Eq.~\eqref{eq:fitler}. Up to $10^7$ shots were used to estimate the logical error probabilities.}
    \label{fig:ler}
\end{figure}

We perform single logical qubit memory experiments at distances $d=3,5,7,9$ and $11$, each consisting of $d$ error-correction cycles of the schedule discussed in Sec.~\ref{sec:schedule}. The experiment is performed in both the $X$ and $Z$ bases: the logical qubit is prepared in $\ket{+}_L$ (resp. $\ket{0}_L$) and the data qubits are read out in the $X$ (resp. $Z$) basis. From the logical error probability $\varepsilon_B$ of the basis $B$'s full experiment, we extract the logical error rate per cycle~\cite{google2024}

\begin{equation}
  \varepsilon_{c,B}=\frac{1}{2}\left(1-(1-2\varepsilon_B)^{1/d}\right),
  \label{eq:lerpercycle}
\end{equation}
which is plotted in Fig.~\ref{fig:ler}. We perform a fit of the form
\begin{equation}
  \varepsilon_{c,B}=\frac{\varepsilon_{T,B}}{\Lambda^{\frac{d+1}{2}}_B}
  \label{eq:fitler}
\end{equation}
where the logical error at the threshold $\varepsilon_{T,B}$  and the logical error suppression factor $\Lambda_B$ are the fitting parameters.

We obtain $\Lambda_X\simeq 4.0$ for the X-basis memory and $\Lambda_Z\simeq 6.5$ for the Z-basis memory. This asymmetry comes from the teleportation-based LDU. The old data atom is measured in the $X$ basis, and its outcome $m$ sets the Pauli-frame correction $Z^m$ on the new data qubit. An error on $m$ therefore acts as a $Z$ error on the data, to which the $X$-basis memory is sensitive but not the $Z$-basis memory. Two mechanisms produce such errors: a readout bit flip of the old atom, and the loss of the old atom after the CZ gate, which leaves the state teleported but $m$ unknown, a heralded $Z$ erasure.

The X-basis value lies above the current experimental demonstrations for a surface code ($\Lambda\simeq 2.14$), achieved by Google on their superconducting Willow processor~\cite{google2024} and by Bluvstein et al. on a neutral-atom processor~\cite{Bluvstein2025}, though below the record $\Lambda\simeq 12$ demonstrated by Quantinuum using a color code~\cite{lavasani2026}. Compared with the neutral-atom platform of~\cite{Bluvstein2025}, we believe there are two important differences. First, their readout is noisier: it misassigns $0.46\%$ of the atoms and loses $0.24\%$. Second, they use no LDU, so a data-atom loss is detected only at the final readout.

\subsection{Capacity and lifetime}
\label{sec:capacitylifetime}

We now ask how long a logical qubit can be stored in Theseus and how many logical patches one interaction zone can support. Both quantities are governed by a trade-off: error-correction cycles remove accumulated noise, but the cycles themselves also introduce errors~\cite{AbuNadaFrequency2017,HaugTiming2026,Marton2025optimalnumberof}. In a core, the number of patches $n$ sets this trade-off: the more patches the core services, the longer each of them waits between two of its own cycles (see Eq.~\eqref{eq:tidle}).

A full core is far from this trade-off. Servicing each of its $n_\mathrm{max}$ patches once takes $232$, $144$, $109$, $86$ and $72\,\mathrm{ms}$ for $d=3$, $5$, $7$, $9$ and $11$, much less than the optimal wait found below, so that a full core is limited by size (the AOD span) and not by time. The runtime model of Sec.~\ref{sec:runtime} depends on where a patch is stored only through the transport distance of Eq.~\eqref{eq:lstore}. For $n>n_\mathrm{max}$ we extend the storage zone along the strip by memory expansion cores: further storage arrays in line with the memory core, placed on its right. We assume that each expansion core has its own independent tweezers which allow to move patches between cores (exchanging at the edges) in parallel to everything that happens in the original core. This means that the service only has to shuttle a patch across all $n_\mathrm{max}$ slots of the original core, as counted in Eq.~\eqref{eq:lstore}; the moves, handovers and power of the expansion cores are not counted. How patches pass between arrays in detail is left for future work.

To quantify the trade-off, we run memory experiments for a core holding $n$ patches, by simulating a single patch through $d$ error-correction cycles and idling it for $T_\text{idle}(d,n)$ between consecutive cycles (see Eq.~\eqref{eq:tidle}). We run these experiments in the $X$ basis, where the logical qubit is expected to be the most vulnerable: it is the only one sensitive to the dephasing accumulated during $T_\text{idle}$.  From the logical error rate per cycle $\varepsilon_{c,X}(d,n)$ of this experiment, we define the logical lifetime $\tau$ as
\begin{align}
  \exp\left(-\frac{n\, t_\text{cycle}(d,n)}{\tau}\right) &= 1 - \varepsilon_{c,X}(d,n)
  \quad\Longrightarrow \nonumber\\
  \tau &= -\,\frac{n\, t_\text{cycle}(d,n)}{\ln\!\big(1-\varepsilon_{c,X}(d,n)\big)} 
  \label{eq:lifetime}
\end{align}
which  represents the inverse of the logical error rate per unit time, i.e. the mean time between two logical faults.\footnote{Note, if one is instead interested in how much logical information is left, for instance 
to compare with the bare physical $T_1$ and $T_2$ times, the relevant quantity is the decay time of the logical polarization, defined as $\tau_\text{pol} = -\,\frac{n\, t_\text{cycle}(d,n)}{\ln\!\big(1-2\,\varepsilon_{c,X}(d,n)\big)}$ which reduces to $\tau_\text{pol} \simeq \tau/2$ in the limit $\varepsilon_{c,X} \ll 1$.}

For $n=1$ the patch never waits for another patch to be serviced, and $\varepsilon_{c,X}(d,1)$ are the error rates of Fig.~\ref{fig:ler}.

\begin{figure}
    \centering
     \includegraphics[width=\columnwidth]{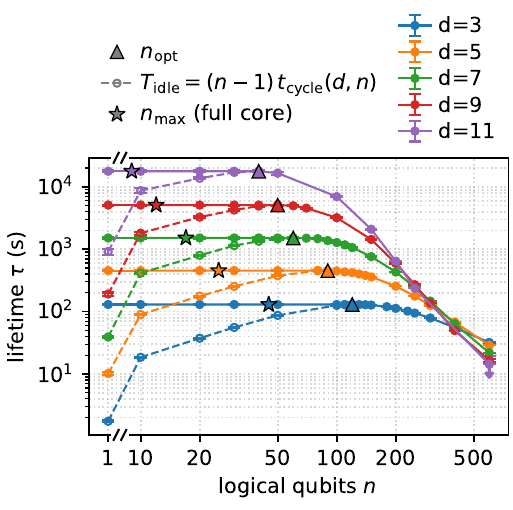}
     \caption{ Lifetime $\tau$ of a logical qubit in the $X$ basis as a function of the number $n$ of patches serviced cyclically by one interaction zone, for surface-code distances $d=3$ to $11$ under the Theseus noise model. Triangles mark the largest lifetime of each curve, reached for $n_\text{opt}$ patches. Open symbols, dashed lines: simulated lifetime for $n < n_\text{opt}$, where each patch waits $T_\text{idle}(d,n)$, Eq.~\eqref{eq:tidle}, between two of its cycles. Filled symbols, solid lines: for $n < n_\text{opt}$, lifetime when the core additionally idles so that each patch waits $T_\text{idle}(d,n_\text{opt})$, i.e.~as long as with $n_\text{opt}$ patches; for $n \ge n_\text{opt}$, the simulated lifetime. Stars indicate full core capacity ($n_\mathrm{max}$) for a single garden without memory expansion. At $d = 11$, $n = 600$ the logical error rate is indistinguishable from $1/2$, so the point is only an upper limit on the lifetime (shown by an arrow).  $10^6$ shots per point, up to $5\times10^6$ around the maximum at $d=7,9,11$.}
     \label{fig:lifetime}
 \end{figure}

 The results are shown in Fig.~\ref{fig:lifetime}. The dashed lines show the lifetime when each patch waits $T_\text{idle}(d,n)$ [Eq.~\eqref{eq:tidle}] between consecutive cycles, i.e.~without gaps between service cycles of consecutive patches. For small $n$ this lifetime increases with $n$: errors introduced by the QEC cycle dominate over idle noise, so the error per cycle barely changes while the servicing period grows. The lifetime reaches a maximum $\tau_\text{max}$ at an optimal number of patches $n_\text{opt}$, beyond which the idle loss and dephasing accumulated during $T_\text{idle}$ begin to dominate. As the code distance increases, $\tau_\text{max}$ grows rapidly, from $1.3\times10^2$\,s at $d=3$ to $1.8\times10^4$\,s at $d=11$, while $n_\text{opt}$ decreases from about $120$ to about $40$, more patches than one core stores at every distance. At $d=11$, the runtime model gives a service interval of approximately $0.34\,\mathrm{s}$ for $40$ patches, compared with $72\,\mathrm{ms}$ to service all nine patches of a full core.

Figure~\ref{fig:lifetime} also shows how many patches one interaction zone can service before their lifetime degrades. As long as cycling through the other patches takes less than the optimal idle time $T_{\text{idle}}(d, n_\text{opt})$, the core can simply wait before returning to a given patch, so its lifetime is unchanged. This produces the plateau in the solid curves while the dashed curves show the lifetime without this extra idling. A full core, with $n_\mathrm{max}<n_\mathrm{opt}$ patches, therefore reaches $\tau_\mathrm{max}$ at every distance. Above $n_\text{opt}$, servicing the other patches takes longer than the optimal wait, and the lifetime decreases.

A secondary effect is that once the number of stored logical qubits $n$ exceeds $n_\text{opt}$, the lifetime decays faster for larger code distances $d$. The cycle time itself grows with $d$, so idling patches wait longer and are exposed to more idle noise. As a result, at a fixed $n$ the lifetime cannot be made arbitrarily long by simply increasing the code distance, and the largest distance allowed by the core does not necessarily yield the longest lifetime. This is illustrated for $n=600$ in Fig.~\ref{fig:lifetime}, where $d=3$ achieves the longest lifetime.

\section{Discussion and outlook}
\label{sec:discussion}
\label{sec:outlook}

We have developed a detailed physical specification of Theseus based on $^{171}$Yb and used the resulting execution schedule together with a noise model based on atomic simulations to evaluate the runtime and logical performance of a neutral-atom quantum memory. The runtime breakdown in Fig.~\ref{fig:cycle} shows that all parts of the schedule contribute on a similar order of magnitude for $d=3$ to 11. We find that
transport costs dominate, split between long and short trips (e.g.~sorting), and that gates are not the main contribution to the service time despite their worse $d^2$ scaling assumed here.
The rest comes from
constant terms such as imaging and reset, which together account for $>1\,\text{ms}$.

The $5$--$8\,\mathrm{ms}$ service-cycle time found here is similar to the $4.45\,\mathrm{ms}$ surface-code rounds measured in Ref.~\cite{Bluvstein2025}, except they use pre-loaded ancillas (i.e.~the cost does not include reset, reload, sorting or imaging), and is an order of magnitude shorter than the $\sim30$--$150\,\mathrm{ms}$ syndrome-extraction cycles of Ref.~\cite{computing2026quantum}.
Our result remains longer than the $1\,\mathrm{ms}$ cycle times often assumed for neutral atoms, e.g.~in recent resource estimates~\cite{Zhou2025,Cain2026,Xue2026}, but such numbers are not supported by specific end-to-end demonstrations or physics-level calculations yet.
Our results show that reaching $1\,\mathrm{ms}$ cycle times will require improvements across all dimensions.

Under our noise model, we obtain logical error suppression factors of $\Lambda_X=4.0$ and $\Lambda_Z=6.5$ for the $X$- and $Z$-basis memories, respectively--larger than the experimentally demonstrated $\Lambda=2.14$ of Ref.~\cite{Bluvstein2025}. At $d=11$ and for the assumed idle parameters, the estimated $X$-basis memory lifetime is almost 5 hours. The logical performance of the memory is mostly limited by the \textsf{CZ} gate errors, both of Pauli and loss type, see Fig.~\ref{fig:noisebudget}. Noise-tailored or better loss-aware decoders could also reduce the logical error.
We found that one interaction zone can maintain more patches than fit within one tone-limited storage region. A single core accommodates nine patches at $d=11$, while the timing model for expanded storage suggests that at least about $40$ patches could share the interaction zone without reducing the lifetime.

Many of our results depend on the specifics of the architecture, which may be improved in many directions.
Faster runtimes might be achieved using faster loss-resolved imaging, more AODs for faster parallel sorting and transport, parallel execution of \textsf{CZ} gates, more powerful lasers for faster shelving, or static gates~\cite{Pecorari2025}.
The \textsf{CZ} gate error may be reduced using different Rydberg levels or gate pulses.
Our layout could also be further optimized, e.g., with a 2D storage, different lane choices or by repositioning the interaction zone for shorter travels.
However, all of these choices have costs and would need to be holistically evaluated to understand the real performance.


The same hardware model can also be used with codes other than the surface code. High-rate qLDPC codes are particularly interesting because one service maintains all $k$ logical qubits of a block. Estimated syndrome-extraction times of $5$--$24\,\mathrm{ms}$ for codes such as $[[300,60,14]]$~\cite{bhardwaj2026} and $8$--$17\,\mathrm{ms}$ for $[[1152,580,\leq 12]]$~\cite{Zhao2026} are comparable to or longer than our surface-code service cycle, which also includes readout, sort and reset, but shorter per logical qubit. Their smaller number of data atoms per logical qubit could also substantially reduce the storage power. Their logical lifetime under the Theseus operating model remains to be evaluated.

Although we develop Theseus as a quantum memory, it incorporates many of the physical operations required for fault-tolerant computation, including atom supply and replacement, transport, one- and two-qubit gates, measurement, and repeated error correction. The schedules and bottlenecks identified here are therefore also relevant to computational architectures based on similar hardware. The $5$--$8\,\mathrm{ms}$ service-cycle time provides an estimate of the time required to perform one round of error correction on an idle logical qubit. At the operating point considered here, the optimal interval between successive rounds exceeds the time required to service every patch in a full core. The interaction zone could therefore, in principle, be used for logical operations between memory services.

The geometry of the refresh step also lends itself to transversal entangling operations between two patches. A second data patch could occupy the sites used by the fresh LDU atoms, allowing pairwise \textsf{CZ} gates between two interleaved blocks~\cite{Bluvstein2023,Zhou2025}. Extending Theseus to fault-tolerant computation would require scheduling logical operations alongside memory services, accounting for the additional transport and errors they introduce, and extending it to multiple cores operating in parallel.
Inter-core transport, decoding latency, feed-forward, magic-state production, and crosstalk between neighbouring cores remain outside the present model.

\begin{acknowledgments}

Claude Opus (versions 4.0–5.5) and Fable (versions 5.1–5.2) assisted in the development of the simulation tools. The authors wrote the manuscript and used AI tools, Claude Opus 5.5 and Astra 6.3, to help refine phrasing and formulation.
SW acknowledges a state grant managed by the French National Research Agency under the Investments of the Future Program with the reference ANR-21-ESRE-0032 ``aQCess - Atomic Quantum Computing as a Service'' and support from the Institut Universitaire de France (IUF). TH is supported by the French government through a CIFRE grant managed by the Association Nationale de la Recherche et de la Technologie (ANRT), convention No. 2025/1625. SSK has benefitted from support provided by the University of Strasbourg Institute for Advanced Study (USIAS), within the French national programme “Investment for the future” (IdEx-Unistra). L.P. was supported by the University of Strasbourg ITT program QMAT and the Interreg programme UpQuantVal. G.P was supported by the French National Research Agency under the Investments of the Future Program projects ANR-21-ESRE-0032 (aQCess), ANR-22-CE47-0013-02 (CLIMAQS), and ANR-22-CMAS-0001 France 2030 (QuanTEdu-France).
QPerfect is a laureate of the i-Lab innovation competition (Concours d'innovation i-Lab 2023), organised by the French Ministry of Higher Education and Research in partnership with Bpifrance. This work was supported by the French government under the France 2030 programme, operated by Bpifrance (grant DOS0221386).

\end{acknowledgments}

\appendix

\section{Noise model and simulation details}
\label{app:noise_model_details}

This appendix specifies how the error model of Table~\ref{tab:noise-model} is translated into the noisy circuits used in Sec.~\ref{sec:ler}. The simulation distinguishes Pauli errors from atom loss so that loss information can be used by the decoder. The gate, readout and reset channels are derived from atomic simulations of the pulse protocols~\cite{whitlock2026}, while the idle parameters are experimentally motivated targets. Leakage probabilities are interpreted as loss.

\subsection{Pauli and loss channels}

Gate errors are represented by Pauli channels,
\begin{equation}
\mathcal{E}(\rho)=\Bigl(1-\sum_{P\neq I}p_P\Bigr)\rho+\sum_{P\neq I}p_P\,P\rho P^\dagger ,
\label{eq:pauli_app}
\end{equation}
obtained by Pauli twirling the modelled gate channels at an effective temperature of $17\,\mu\mathrm{K}$ (Appendix~\ref{app:physical}), averaged over all gate pulses. For the \textsf{CZ} we keep all sixteen terms, renormalised by the probability that neither
atom leaks: $p_{ZI}=5.4\times10^{-4}$, $p_{IZ}=4.8\times10^{-4}$, $p_{ZZ}=1.6\times10^{-4}$ and
$p_{XI}=p_{YI}=p_{IX}=p_{IY}=4.7\times10^{-5}$, the other terms being below $5\times10^{-9}$.

The modelled Hadamard gate error, averaged over all gate pulses, is $2.9\times10^{-4}$, with leakage below $2\times10^{-7}$. We neglect the wait for the Larmor phase, up to one nuclear Larmor period ($13.3\,\mu\mathrm{s}$ at $100\,\mathrm{G}$), which we assume is absorbed in the adjacent moves. The Hadamard is modelled with all three terms
$p_X=6.8\times10^{-5}$, $p_Y=1.1\times10^{-4}$, $p_Z=1.1\times10^{-4}$. A Hadamard layer also acts on the non-driven nearest neighbours of a driven atom, $3\,\mu$m away at rest. We apply to every such neighbour, once per driven neighbour, the twirled channel of a neighbour in the tilt plane of the Raman beams, $p_X=3.6\times10^{-6}$, $p_Y=2.2\times10^{-4}$, $p_Z=8.5\times10^{-7}$; a neighbour perpendicular to that plane would see $7.9\times10^{-5}$, and diagonal neighbours are negligible.

Atom loss is kept as a separate channel. In particular, \textsf{CZ} leakage is modelled as
an independent loss of each atom with $p_{\mathrm{loss}}=1.2\times10^{-3}$, uncorrelated
with the Pauli channel.

\subsection{Duration-dependent idle noise}

Idle noise is determined by the duration assigned by the hardware schedule. For an idle interval \(t\), vacuum loss is modelled as
\begin{equation}
p_{\mathrm{loss}}(t)=1-e^{-t/\tau_\mathrm{vac}},
\qquad
\tau_\mathrm{vac}=50\,\mathrm{s},
\label{eq:idle_loss_app}
\end{equation}
Idle quasi-static and inhomogeneous dephasing noise over a duration $t$ scales the off-diagonal element of the density matrix by a Gaussian envelope $C(t) = e^{-(t/T_2^*)^2}$. For simulation purposes, we approximate its action using a Pauli Z noise channel of strength $p_Z(t)$ where the same off-diagonal element is scaled by $1-2p_Z(t)$. Equating both terms gives
\begin{equation}
p_Z(t)=\frac{1-e^{-(t/T_2^*)^2}}{2},
\qquad
T_2^*=10\,\mathrm{s}.
\label{eq:idle_dephasing_app}
\end{equation}

Idle channels are applied only during intervals in which the atom is not undergoing another modelled operation.

For each atom, we merge consecutive idle intervals before evaluating the Gaussian dephasing channel. The storage interval includes the wait for other patches and the time the atom remains idle in storage during its own service. We sample dephasing independently for each atom and each uninterrupted interval, neglecting correlated detunings.

\subsection{Imaging and heralded loss}

Readout errors act immediately before each measurement.  Bitflip errors occur with probability $1.05\times10^{-3}$. Loss due to a present atom dark in both images happens with probability $1.8\times10^{-4}$. In the circuit simulations, an empty site is always reported as empty. The two images therefore provide both the teleportation outcome and an occupancy flag.

\subsection{Reset loss}
The readout consists of two images (Sec.~\ref{sec:physical-architecture}). Atoms in $\ket{1}$ fluoresce in both images, whereas atoms in $\ket{0}$ are pumped to $\ket{1}$ only after the first image and are therefore imaged once. An atom read out correctly may still be lost to the heating of the images, with probability $(5.5\pm1.7)\times10^{-4}$ for either outcome. Atoms lost this way are not detected and will not be replaced during the subsequent sorting and reset. We model this as an independent per-atom loss $p_{\mathrm{loss}}=5.5\times10^{-4}$ after every reload, and the handovers and moves of the sort carry no further loss. This is an upper bound: an atom in $\ket{1}$ lost between the two images is seen by the sort, and if all losses of atoms in $\ket{1}$ fell between the two images, the average would be $3.0\times10^{-4}$.

The reset itself adds no loss and no bit flip, and the handovers of the sort are between traps of equal depth and therefore lossless.

\subsection{Ramps and handovers}

Handovers between traps of equal depth are modelled as lossless. We model transport losses as independent per-atom events, with probability $10^{-5}$ per move outside sorting and $10^{-4}$ per ramp in either direction. We assign no Pauli error to the ramps. The assumed ramp loss is the upper end of the atomic simulation, which gives $0.5$--$1\times10^{-4}$ for a ramp down to $4\,$mW and no loss on a ramp up (Appendix~\ref{app:physical}), whereas Ref.~\cite{sharma2026loss} assigns $2\times10^{-3}$ to each transfer between a static and a moving trap on the basis of current experiments. At that value a data atom would lose a further $4\times10^{-3}$ per service cycle in the two transfers to and from storage, compared with a first-order leakage estimate of $7.2\times10^{-3}$ for a bulk data position. The four stabiliser \textsf{CZ} gates contribute one atom exposure each and the teleportation \textsf{CZ} gate contributes two.

\subsection{Logical-error sampling}

For a given code distance, the complete service-cycle schedule is converted into a noisy Clifford circuit by attaching the channels above to the corresponding instructions and idle intervals. Atom-loss events are simulated separately from Pauli errors, and the resulting syndrome record is decoded with the loss-aware MWPM procedure described in Sec.~\ref{sec:decoding}. The logical error probability of the full memory experiment is then converted to the per-cycle rate using Eq.~\eqref{eq:lerpercycle}.

\section{Physical operating point}
\label{app:physical}

The durations of Table~\ref{tab:isa} and the gate, readout and reset channels of Table~\ref{tab:noise-model} refer to one physical operating point. The atomic simulations are performed with AtomTwin~\cite{whitlock2026} for $^{171}$Yb in $759\,$nm tweezers of waist $0.7\,\mu$m at a bias field of $100\,$G. Table~\ref{tab:provenance} lists the values used in this work next to the simulated estimates.

\begin{table*}[tbp]
\caption{Values used in this work and the AtomTwin estimates at the operating point. Every value used agrees with the estimate within its uncertainty or is more pessimistic, except the idle parameters, which are targets, and the crosstalk of the \textsf{CZ}, which is not modelled. The gate estimates are at an effective temperature of $17\,\mu$K. Losses per atom refer to the present schedule, with four ramps per service cycle.}
\label{tab:provenance}
\centering
\footnotesize
\renewcommand{\arraystretch}{1.08}
\begin{tabularx}{\textwidth}{@{}l >{\raggedright\arraybackslash}p{4.2cm} >{\raggedright\arraybackslash}X@{}}
\toprule
Quantity & Value used & Estimate or reference \\
\midrule
\multicolumn{3}{@{}l}{\emph{Gates}} \\
Hadamard: duration, Pauli error & $0.5\,\mu$s, $2.9\times10^{-4}$ & $0.5\,\mu$s, $2.9\times10^{-4}$ at $17\,\mu$K \\
Hadamard: error on neighbours & $2.3\times10^{-4}$ per driven neighbour at $3\,\mu$m & $2.3\times10^{-4}$ in the tilt plane and $7.9\times10^{-5}$ across it at $3\,\mu$m, $<10^{-6}$ at $4\,\mu$m \\
\textsf{CZ}: duration & $2.5\,\mu$s & $2.5\,\mu$s \\
\textsf{CZ}: $p_{ZI}, p_{IZ}, p_{ZZ}$ & $5.4, 4.8, 1.6\times10^{-4}$ & $5.4, 4.8, 1.6\times10^{-4}$ at $17\,\mu$K \\
\textsf{CZ}: $p_{XI} = p_{YI} = p_{IX} = p_{IY}$ & $4.7\times10^{-5}$ & $4.7\times10^{-5}$ at $17\,\mu$K \\
\textsf{CZ}: leakage per atom & $1.2\times10^{-3}$ & $1.2\times10^{-3}$ at $17\,\mu$K \\
\textsf{CZ}: error on neighbours & not modelled & $4\times10^{-7}$ on the nearest spectator, $9\times10^{-4}$ with the spot $0.2\,\mu$m off \\
\midrule
\multicolumn{3}{@{}l}{\emph{Readout and reset}} \\
Imaging: duration & $750\,\mu$s & $750\,\mu$s \\
Imaging: $0\leftrightarrow1$ flip & $1.05\times10^{-3}$ & $1.05\times10^{-3}$ at $4\,$mW \\
Imaging: present atom read as lost & $1.8\times10^{-4}$ & $(2\pm1)\times10^{-4}$ \\
Imaging: empty site read as atom & not modelled & $6\times10^{-4}$ conditional on an empty site \\
Loss in readout and reset & $5.5\times10^{-4}$ & $(5.5\pm1.7)\times10^{-4}$ in the readout, none in the reset \\
Reset: duration & $500\,\mu$s & $500\,\mu$s at $7.5\,$mW \\
\midrule
\multicolumn{3}{@{}l}{\emph{Transport}} \\
Move: loss & $10^{-5}$ & $\lesssim10^{-5}$ \\
Ramp: loss & $10^{-4}$ & $0.5$--$1\times10^{-4}$ on a ramp to $4\,$mW \\
\midrule
\multicolumn{3}{@{}l}{\emph{Idle}} \\
$T_2^*$ & $10\,$s & target (not simulated); $3.7\,$s measured~\cite{Jenkins2022} \\
$\tau_\mathrm{vac}$ & $50\,$s & target (not simulated); $23\,$min measured in a Cs tweezer array~\cite{Manetsch2025} \\
\bottomrule
\end{tabularx}
\end{table*}

\paragraph{Trap depths.}
Stored atoms and atoms being imaged are held at $4\,$mW per site ($U_0/k_B = 220\,\mu$K, with the polarizability of Ref.~\cite{Kroeze2025}). Shallower traps lose atoms from the thermal tail, and deeper imaging traps mix the nuclear-spin states through the tensor light shift of $^3P_1$: at $7.5\,$mW the readout flip grows from $1.0\times10^{-3}$ to $3.4\times10^{-3}$. Every site that moves or holds an atom during a gate, the sort or the reset is at $7.5\,$mW ($412\,\mu$K), so that an atom changes depth only in the four $100\,\mu$s ramps of a service cycle. Deeper moving traps would allow faster moves, but the atoms are hotter after the ramp ($T\propto\sqrt{U_0}$): at $24$ and $51\,$mW the \textsf{CZ} infidelity rises to $5.2$ and $7.1\times10^{-3}$. The $500\,\mu$s reset at $7.5\,$mW returns the atoms at $12.6\,\mu$K with no atom lost in $2\times10^4$.

\paragraph{Gates.}
Each Hadamard is compiled to a single $0.5\,\mu$s $R_x(\pm\pi/2)$ Raman pulse, equivalent up to a virtual $Z$ rotation and the Pauli frame, from a pair of $556\,$nm beams at $\pm20^\circ$ in the $yz$ plane (the tilt plane of Appendix~\ref{app:noise_model_details}), with opposite circular polarisations, a $2\,\mu$m waist and a detuning of $+3.0\,$GHz from $^3P_1$, $F'=1/2$; its error is dominated by the thermal spread of the atom positions across the addressing beams. The \textsf{CZ} on a pair at $r_\mathrm{CZ} = 2\,\mu$m consists of a clock transfer of both atoms to $^3P_0$, a time-optimal Rydberg pulse~\cite{Jandura2022} with the tweezers off, a light-shift pulse that cancels the single-qubit phases, and the clock transfer back, $2.5\,\mu$s in total. At an effective temperature of $17\,\mu$K its modelled infidelity, averaged over pulses, is $3.5\times10^{-3}$, of which the decay of the Rydberg and $^3D_1$ states contributes $2.3\times10^{-3}$ and thermal motion the rest. The clock light is a single flat-top spot ($\sim\!165\,$mW at $578\,$nm) steered from pair to pair, which requires a fast acousto-optic repointing ($\sim0.2\,\mu$s) that the serial \textsf{CZ} schedule does not count. The gate channels of Table~\ref{tab:noise-model} are those of this operating point, at an effective temperature of $17\,\mu$K in $7.5\,$mW traps. This is above the $13\,\mu$K estimated after the reset, the moves and the trap blinks of the gates, and covers heating that is not modelled.

\paragraph{Readout and reset.}
The readout consists of two $367.5\,\mu$s images separated by a $10\,\mu$s pump pulse and followed by a $5\,\mu$s wait for the decay of $^3P_1$, $750\,\mu$s in total. Camera background causes an empty site to be read as occupied with probability $6\times10^{-4}$. At $n=1$, this corresponds to approximately $2$--$5\times10^{-6}$ per readout site expected to contain a data or syndrome atom. The simulations omit these events and any vacancies introduced by sorting falsely occupied reservoir sites. Heating in the readout loses $(5.5\pm1.7)\times10^{-4}$ of the atoms, the reload loss of Table~\ref{tab:noise-model}, and the reset leaves no measurable population in $\ket{0}$.

\paragraph{Transport.}
Because the atoms that leave a trap start near its edge, the losses of successive moves are not independent. We therefore follow $4\times10^4$ simulated atoms through the moves and ramps of a full service cycle in order, for $d=7$ and $11$ and for the nearest and the mean storage slot of a full core. With minimum-jerk moves at a peak acceleration of $271\,g$ the in-zone moves heat a data atom by less than $0.5\,\mu$K, and the losses are those of Table~\ref{tab:provenance}, mostly on the ramps down to $4\,$mW, with no resolved dependence on code distance or storage distance in the cases studied. With constant acceleration and deceleration of the same duration the in-zone moves heat the atoms by $4.9\,\mu$K instead, and a data atom is lost with probability $0.9$--$1.1\times10^{-3}$. The simulations start from atoms at $16.5\,\mu$K, hotter than after the reset, and contain the inertial force only; intensity variations across the deflector bandwidth and intermodulation between tones are not included.

\paragraph{Effects not included in the noise model.}
Photons scattered during imaging and cooling in the SPAM zone can be absorbed by stored atoms on the $^1S_0$--$^3P_1$ line. We assume that a light-shield beam detuned from the $680\,$nm $^3P_1$--$^3S_1$ transition shifts the stored atoms out of resonance. The logical simulations neglect residual scattering, so the lifetime estimates assume that this source of dephasing is negligible. Releasing the interaction-zone atoms during each Rydberg pulse heats them by less than $0.1\,\mu$K per service, since each release is much shorter than a trap period; this is covered by the effective temperature of $17\,\mu$K.

\section{Service-cycle schedule}
\label{app:schedule}

Table~\ref{tab:moveorder} lists the steps of one service cycle in order, with the role of each of the three arrays and the duration of each step. Figure~\ref{fig:epsilon-order} shows steps 1--7, and the Supplemental Material animates the complete cycle.

\begin{table*}[tbp]
\caption{Operations on the critical path of one service cycle; the reservoir extraction runs in parallel on the reservoir claw (steps 12 and 1--6). Durations are with only one patch in storage, rounded individually. Handovers take no time. The storage garden ramps the traps of a patch before step~2 and after step~6, and their duration is therefore amortized.}
\label{tab:moveorder}
\centering
\footnotesize
\renewcommand{\arraystretch}{1.1}
\setlength{\tabcolsep}{3pt}
\begin{tabularx}{\textwidth}{@{}r >{\raggedright\arraybackslash}p{2.45cm} >{\raggedright\arraybackslash}X >{\raggedright\arraybackslash}X >{\raggedright\arraybackslash}X >{\raggedright\arraybackslash}p{1.95cm}@{}}
\toprule
Step & Operation & Claw & Garden & Reservoir claw & Duration \\
\midrule
1 & Fresh block to the interaction zone & Takes the fresh LDU atoms and syndrome ancillas in the SPAM zone and carries them $6d+3\,\mu$m & SPAM zone hands them over; interaction zone takes them & -- & $T(6d+3)$ \\
2 & Data fetch & Takes the data patch from storage, hops one lane and carries it $L(d,n)$ to the interaction zone, where it holds it on the shuttle lanes & Storage hands the patch over & -- & $T(3)+T(L)$ \\
3 & LDU: Hadamard on the LDU atoms, $d^2$ serial \textsf{CZ}, Hadamard on the LDU atoms and the old data & Holds the data; moves it $1\,\mu$m to the LDU atoms and back & Holds the LDU atoms and the syndrome ancillas & -- & $2T(1)+d^2t_\mathrm{CZ}$ ${}+1\,\mu$s \\
4 & Lift & Also takes the LDU atoms, now the new data; lifts both blocks by one lane and drops the old data & Hands over the new data; takes the old data & -- & $T(3)$ \\
5 & Syndrome extraction: five layers, $4d(d-1)$ serial \textsf{CZ}, six Hadamard layers (14 shots) & For each layer, moves the new data $\sqrt{10}\,\mu$m from rest to $r_\mathrm{CZ}$ above or below the ancillas, and back to rest & Holds the syndrome ancillas and the old data & -- & $10\,T(\sqrt{10})$ ${}+4d(d-1)\,t_\mathrm{CZ}$ ${}+7\,\mu$s \\
6 & Data return & Carries the new data $L(d,n)$ back and hops one lane & Storage takes the patch & -- & $T(L)+T(3)$ \\
7 & Readout set to the SPAM zone & Takes the old data and the syndrome ancillas, hops one lane and carries them $6d+3\,\mu$m & Interaction zone hands them over & Takes them, beside the reservoir atoms & $T(3)+T(6d+3)$ \\
8 & Ramp & -- & -- & Lowered to the imaging depth & $t_\mathrm{ramp}$ \\
9 & Readout: two images & -- & -- & Holds the readout set and the reservoir atoms & $750\,\mu$s \\
10 & Ramp & -- & -- & Raised to the transport depth & $t_\mathrm{ramp}$ \\
11 & Sort & Takes one column at a time, moves its atoms onto their sites and drops them; surplus atoms are discarded & SPAM zone takes the sorted atoms & Hands over its columns one at a time & $(2d+1)\,T(3)$ \\
12 & Cooling and reset & -- & SPAM zone holds the next fresh block & -- & $500\,\mu$s \\
\bottomrule
\end{tabularx}
\end{table*}

\bibliographystyle{apsrev4-2}
\bibliography{theseus}

\end{document}